\documentclass[sigconf]{acmart}

\setcopyright{none}
\acmConference[ICAIF '26]{ACM International Conference on AI in Finance}
  {November 14--17, 2026}{Milan, Italy}
\acmYear{2026}
\copyrightyear{2026}
\acmDOI{}
\acmISBN{}

\usepackage{array}
\usepackage{multirow}
\usepackage{tabularx}
\usepackage{colortbl}
\usepackage[ruled,vlined,linesnumbered]{algorithm2e}
\usepackage{amsthm}
\usepackage{enumitem}

\newcolumntype{L}[1]{>{\raggedright\arraybackslash}p{#1}}
\newcolumntype{Y}{>{\raggedright\arraybackslash}X}
\definecolor{LLRRow}{HTML}{FFF0E4}
\definecolor{GainRow}{HTML}{FFF7EF}
\definecolor{BlockRow}{HTML}{F3F6F8}
\definecolor{GainGreen}{HTML}{2E7D32}

\theoremstyle{plain}
\makeatletter
\@ifundefined{proposition}{\newtheorem{proposition}{Proposition}}{}
\@ifundefined{corollary}{}{}
\makeatother

\newcommand{\gain}[1]{\textcolor{GainGreen}{\emph{#1}}}

\begin{document}

\title{Lead-Lag Origination for Prioritizing Financial KOL Narratives}

\settopmatter{printccs=true, printacmref=true}

\author{Yuncong Liu}
\authornote{Asian Institute of Digital Finance.}
\email{yuncongliu@u.nus.edu}
\affiliation{%
  \institution{National University of Singapore}
  \city{}
  \country{Singapore}
}

\author{Yao Lu}
\authornote{School of Computing. Corresponding author.}
\email{luyao@comp.nus.edu.sg}
\affiliation{%
  \institution{National University of Singapore}
  \city{}
  \country{Singapore}
}

\begin{abstract}
LLM-based financial agents increasingly use external information streams for
forecasts, alerts, and trading decisions. Financial social media often reacts
before slower channels, but its value is concentrated in the brief window
before cascades, resharing, or popularity become observable. Raw-feed ingestion
uses that window poorly: LLMs must choose among many weakly separated
candidates, raising cost and often lowering selection quality.

Across an approximately 20-million-post financial KOL archive, we identify a
stable lead-lag origination structure. Its account roles persist across time and symbols yet
are nearly orthogonal to audience size, consistent with distinct roles in
financial information production: narrative originators and amplifiers. This
structure captures a pre-cascade layer of information intermediation before
collective attention becomes visible. We encode posting-time-adjusted account
roles and the divergence of temporal-precedence flow in the \textbf{Lead-Lag Router
(LLR)}, a lightweight point-in-time router for newly originated narratives.
LLR consistently prioritizes future high-reach narratives at origination and
provides a near-free front end for downstream agents, improving
narrative triage and early detection with microsecond-level latency and no token
cost.

\end{abstract}

\ccsdesc[500]{Information systems~Learning to rank}
\ccsdesc[300]{Information systems~Social networks}
\ccsdesc[100]{Information systems~Decision support systems}

\keywords{financial social media, lead-lag networks, narrative routing,
learning to rank, financial agents, information diffusion}

\maketitle


\section{Introduction}\label{sec:intro}
\begingroup
\makeatletter
\let\@footnotetext\@footnotetext@nolink
\makeatother
\stepcounter{footnote}
\footnotetext{\phantomsection\label{fn:symbol-panel}The panel comprises AAPL, MSFT, NVDA, TSLA, AMZN, META, GOOGL, AMD, MSTR, COIN, HOOD, PLTR, SPY, QQQ, BTC, ETH, and SOL.}
\endgroup

\begin{table}[!t]
\centering
\scriptsize
\setlength{\tabcolsep}{1.8pt}
\renewcommand{\arraystretch}{1.06}
\caption{Archive scale and structural validation.}
\label{tab:origination_evidence}
\begin{tabularx}{\columnwidth}{@{}c c @{\hspace{12pt}{\color{black!28}\vrule width .35pt}\hspace{4pt}} c c >{\centering\arraybackslash}X@{}}
\toprule
\multicolumn{2}{c}{\textbf{Archive scale}} &
\multicolumn{3}{c}{\textbf{Structure validation}} \\
\cmidrule(lr){1-2}\cmidrule(lr){3-5}
Measure & Value & Test & Estimate & Evidence \\
\midrule
Period & 2009--2026 & Directionality & $.716/.618$ & obs./null; $p=1/2001$ \\
Posts & $19.87$M & Cashtag breadth & $117/127$ & BH--FDR $5\%$ \\
KOLs & $3{,}702$ & Time stability & $\rho=.447$ & $n=2{,}104$; $p=6\times10^{-104}$ \\
Co-mention posts & $545{,}002$ & Shuffle null & 95th $=.037$ & -- \\
Events & $98{,}998$ & Symbol stability & $\rho=.50$ & $n=279$; $p=5\times10^{-19}$ \\
Cashtags & $28{,}146$ & Follower count & $\rho=-.068$ & $n=641$ \\
Account pairs & $24{,}487$ & Original posts & $16/17$ & $p<.01$ \\
\bottomrule
\end{tabularx}
\end{table}

LLM-based trading and forecasting agents increasingly use external information
streams~\cite{zhang2024multimodal,xiao2024tradingagents,li2026r,
tang2025alphaagent,xia2026agentic}, shifting part of the bottleneck from
reasoning to input selection. Financial social media is attractive because it
is early, but it is also noisy, identity-dependent, and useful only briefly;
real-time streams remain understudied in LLM trading agents~\cite{ding2026large}.
Market-moving posts can lose value within seconds~\cite{scharnowski2024social},
whereas popularity becomes observable only after diffusion. The operational
question is therefore which newborn narratives merit reasoning before
consensus forms.

Current systems typically read each post, aggregate sentiment, or wait for
early popularity. Per-post reading makes raw-feed intake expensive, while
popularity-based signals arrive only after reshares and adopters have revealed
part of the cascade. Neither directly addresses the earlier selection decision.

\begin{figure*}[t]
  \centering
  \includegraphics[width=\textwidth,pagebox=cropbox]{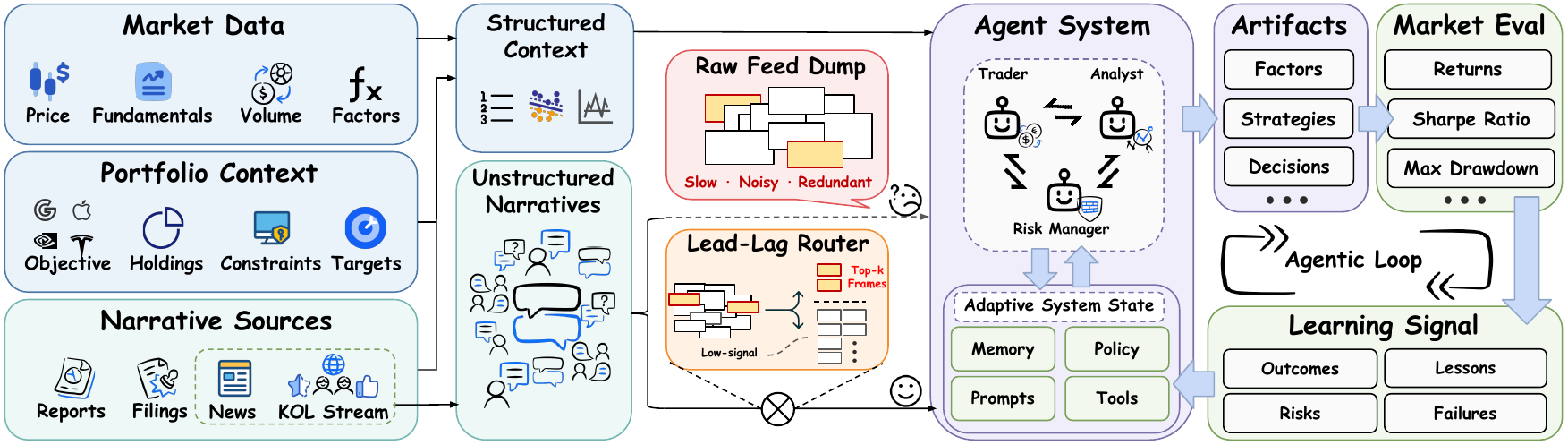}
  \caption{LLR as a narrative-intake layer for financial agents. Structured
  market and portfolio context enters the agent directly; LLR routes newly
  originated KOL narratives before downstream reasoning, leaving the rest of
  the agentic loop unchanged.}
  \Description{Workflow showing market and portfolio context entering a
  financial agent directly, while unstructured KOL narratives pass through the
  Lead-Lag Router before downstream reasoning and evaluation.}
  \label{fig:llr_agent_workflow}
\end{figure*}

Reading the raw feed is costly and can also hurt selection. In our triage study,
the same LLM captures less follower-weighted reach from $30$ candidates than
from a router-produced shortlist of ten because the larger pool contains more
near-duplicates and weak signals. It also raises token cost and gives a noisy
selector more opportunities to choose the wrong item. We therefore place a
point-in-time router before expensive reasoning;
Figure~\ref{fig:llr_agent_workflow} shows how it filters KOL narratives while
leaving the downstream agent unchanged.

\begin{figure}[!b]
  \centering
  \includegraphics[width=\columnwidth,pagebox=cropbox]{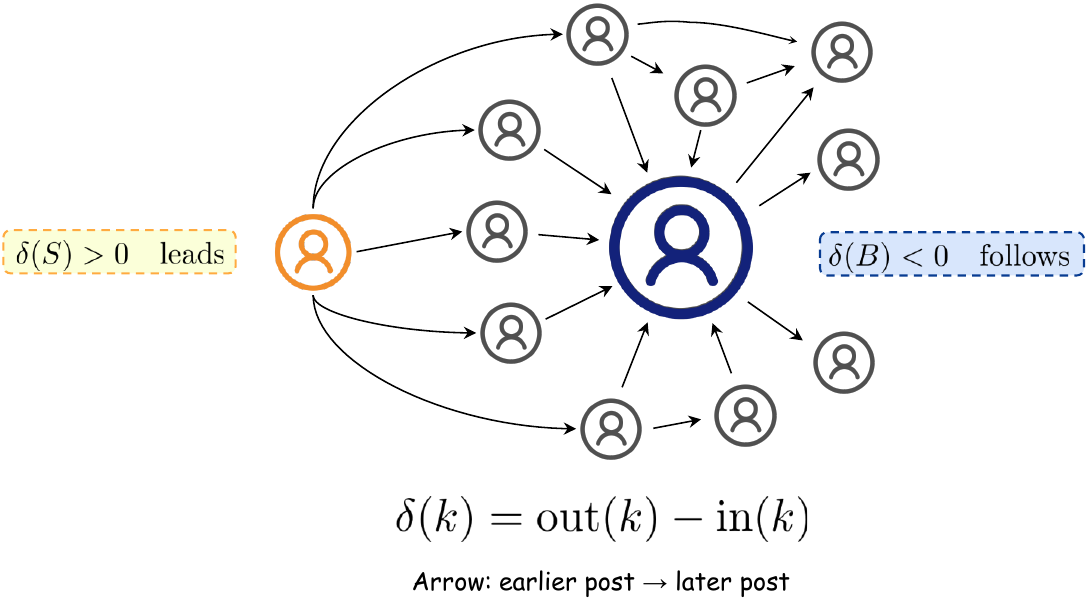}
  \caption{Lead-lag flow as net temporal precedence.}
  \Description{Directed posting-order graph contrasting an account that
  repeatedly leads co-attending accounts with a prominent account that tends to
  follow, illustrating origination separately from audience size.}
  \label{fig:origination_flow}
\end{figure}

At origination, such a router can use only the originator, event context, and
prior account history. We ask whether financial Key Opinion Leader (KOL)
streams contain a persistent signal of who introduces narratives before
collective attention forms. The archive reveals stable posting-order roles
across time and symbols that are nearly orthogonal to follower count, separating
narrative origination from attention amplification. Some accounts repeatedly
enter asset discussions before others: a small account can lead, while a large
central account can still follow. In Figure~\ref{fig:origination_flow}, arrows
encode first-post order in prior co-mention events rather than follow links or
retweets; the inferred role also adjusts for habitual posting hour.

We validate this \emph{lead-lag origination structure} at two scales
(Table~\ref{tab:origination_evidence}). A 2009--2026 archive contains $19.87$M
posts from $3{,}702$ KOLs. Structural estimation uses $545{,}002$ co-mention
posts forming $98{,}998$ cashtag-day events and $24{,}487$ recurrent account
pairs. Pairwise directionality is $.716$, versus $.618$ after within-event time
shuffling, and is significant for $117/127$ measurable cashtags. On a dense
$17$-symbol panel,\textsuperscript{\ref{fn:symbol-panel}}
account roles correlate $.447$ across adjacent windows and
$.50$ across disjoint symbol sets, far above the shuffle null, but only $-.068$
with follower count. The hierarchy also remains significant for original posts
in $16/17$ symbols, indicating that resharing alone does not create the pattern.

These results identify a pre-cascade layer of financial information
intermediation in which persistent early entry differs from audience reach,
without implying private information or causal price discovery. Audience size
proxies amplification capacity, whereas the lead-lag role captures repeated
early entry; the accounts introducing a view need not be those that later make
it visible. The \textbf{Lead-Lag Router} (LLR) encodes this structure in a
point-in-time ranker that uses no post text after frame formation. It ranks
newborn narratives by future follower-weighted reach and serves unchanged
downstream systems through narrative ranking, LLM triage, and early
attention-breakout detection.

\paragraph{Contributions.}
\begin{itemize}[leftmargin=0.15in]
  \item We identify and archive-scale validate a persistent financial narrative-origination structure distinct from audience size.
  \item We show that degree-normalized temporal precedence, rather than centrality or popularity, carries the useful graph signal and that identity shuffling removes the gain.
  \item We introduce LLR, a microsecond, text-free router that outperforms the evaluated encoders and LLMs and improves triage and early-event detection.
\end{itemize}

\section{Related Work}

\paragraph{Financial Agents and Intake Routing.}
Financial agent systems increasingly integrate market data and external
information into forecasts and trading decisions~\cite{zhang2024multimodal,
xiao2024tradingagents, li2026r, tang2025alphaagent, xia2026agentic}. Related
systems optimize execution across dependent agent calls or route queries to
reward models~\cite{wadlom2026efficient, wu2026reward}; cost-aware LLM cascades
and retrieval pipelines likewise narrow inputs before expensive reasoning
\cite{chen2023frugalgpt, glass2022re2g}. LLR instead routes financial
narratives themselves, allocating scarce analytical attention before diffusion
using historical origination structure rather than query--document relevance
or model confidence.

\paragraph{Signals in Financial Social Media.}
Financial social media both produces market interpretations and allocates
attention. Text, discussion, and sentiment carry signals about market
outcomes~\cite{tetlock2007giving, koa2024learning, antweiler2004all, ranco2015effects}, while
finfluencer identity, analyst recommendations, and expert track records also
matter~\cite{kakhbod2023finfluencers, hayes2024under, barber2001can,
zhou2025unleashing}. These studies ask what is said, who commands attention, or
whose advice succeeds; recent work also studies policy completion from
financial KOL discourse~\cite{liu2026missing}. LLR models the pre-diffusion
division between accounts that introduce asset narratives and those that
amplify them as financial information intermediation.

\paragraph{Cascades and Popularity Prediction.}
Cascade models predict popularity from observed or modeled diffusion. DeepCas
learns from early cascade structure~\cite{li2017deepcas}, whereas CasMS spans a
zero-observation generation stage and later diffusion
stages~\cite{zhou2024modeling}. At generation, CasMS still uses message content
and static social-graph position; later stages add diffusion evidence. LLR
instead scores a newly originated frame without text or observed diffusion.

\paragraph{Influence, Precedence, and Graph Operators.}
Existing influence measures capture several account properties. Follower
count is a weak proxy~\cite{cha2010measuring}; PageRank and HITS score recursive
connectivity~\cite{page1999pagerank, kleinberg1999authoritative}; Romero et
al.\ model influence and passivity~\cite{romero2011influence}; stable-influencer
work tracks persistent success~\cite{yamada2025identifying}; and node2vec learns
latent position from random-walk neighborhoods~\cite{grover2016node2vec}. The
closest structural ancestor is iRank~\cite{adar2004implicit}, which builds a
temporal-precedence graph over shared referents but scores it with
PageRank-style centrality; Menezes et al.\ likewise classify precursors and
laggards without a forward prediction target~\cite{menezes2010precursors}.
Building on this line, LLR replaces descriptive centrality with a
degree-normalized divergence operator and uses it as a forward, point-in-time
financial-routing signal. We validate the resulting origination structure at
archive scale in financial KOL streams
(Table~\ref{tab:origination_evidence}). On the same
graph, the net-lead rate outperforms centrality scores
(\S\ref{sec:ablation}). Centrality measures access to attention; divergence
measures repeated precedence in introducing asset narratives.

\paragraph{Directional Ranking and Hodge Structure.}
HodgeRank identifies divergence as the source term of an antisymmetric
comparison flow~\cite{jiang2011statistical}, and Hodge methods have been applied
to financial return networks to recover causal hierarchy~\cite{wand2024causal}.
LLR degree-normalizes this source term, yielding a one-step local approximation
to the global potential for pre-cascade financial information intake rather
than a standalone descriptive ranking.

\section{Problem Formulation}\label{sec:task}

Given this role separation, a financial agent faces an operational decision:
should it spend scarce reasoning capacity on a new asset narrative? Before any
cascade forms, we cast this as point-in-time narrative ranking.

\subsection{Point-in-time narrative ranking}
Let $\mathcal{K}$ be the set of KOL accounts. A post is
$(k,\tau,c,x)$, with author $k$, timestamp $\tau$, symbol $c$, and text $x$.
An event is a symbol-day pair $e=(c,d)$ with at least $\kappa{=}8$ participating
KOLs. Within an event, streaming novelty detection groups posts into frames
(\S\ref{sec:frames}). A frame $f$ is the routing unit, with origination time
$\tau_0(f)$ and originator $k_0(f)$ given by its earliest post.

The label is same-day future follower-weighted reach:
\begin{equation}
\begin{aligned}
R(f)&=\sum_{k\in \mathrm{adopt}(f)}\mathrm{fol}(k),\\
\mathrm{adopt}(f)&=\{k\neq k_0(f):\tau_k(f)>\tau_0(f)\},
\end{aligned}
\label{eq:reach}
\end{equation}
where $\tau_k(f)=\min\{\tau:(k,\tau)\in f\}$. We rank by $\log(1{+}R(f))$.
This label measures subsequent reach within the financial attention
network, not price impact or trading profitability; it is realized only after
$\tau_0(f)$ and is unavailable at routing time.

The point-in-time constraint is
\[
\phi(f)\in\sigma\!\bigl(k_0(f),C_0(f),H_{<B}(k_0(f))\bigr),
\]
where $C_0(f)$ is context at $\tau_0(f)$ and $H_{<B}(k)$ is account history
before the evaluation block. The ranker may not use later adopters, reshares,
partial popularity, or future same-day posts. Each event contributes its first
$K{=}10$ frames by origination order, scored by
\begin{equation}
s_\psi:\phi(f)\mapsto\mathbb{R},\qquad
\phi(f)=\big(\phi_{\mathrm{ctx}}(f),\phi_{\mathrm{orig}}(f)\big).
\label{eq:task}
\end{equation}
Evaluation uses NDCG@3 and Hit@1 as primary top-of-list metrics. Text
embeddings form frames, but neither $\phi_{\mathrm{orig}}$ nor the final scorer
reads post text
(\S\ref{sec:trait}, \S\ref{sec:ranker}).

\subsection{Why routing precedes reasoning}\label{sec:dilution}
A financial agent has bounded reasoning capacity, so feeding the whole
candidate pool to an LLM is not a neutral baseline. A larger pool gives a noisy
selector more opportunities to choose a non-best item. Model any selector as
\[
\hat s_i=v_i+\varepsilon_i,\qquad \hat b=\arg\max_i\hat s_i,
\]
where $v_i$ is true value, $\varepsilon_i$ is independent zero-mean
$\sigma$-sub-Gaussian noise, and $b^\star=\arg\max_i v_i$. For any candidate
set $S$ containing $b^\star$, let
$\mathrm{cap}(S)=\Pr[\arg\max_{i\in S}\hat s_i=b^\star]$.

\begin{proposition}[Pre-filtering and selector capacity]\label{prop:dilution}
For a fixed target, $\mathrm{cap}(S)\ge\mathrm{cap}(P)$ whenever
$b^\star\in S\subseteq P$. If a pre-filter returns
$\mathcal{F}\subseteq P$ before the selector noise is drawn (equivalently,
independently of that noise conditional on candidate values), with recall
$\rho=\Pr[b^\star\in\mathcal{F}]$, then
\begin{equation}
\mathrm{cap}(\text{filter}\!\to\!\text{selector})
=\rho\,\Pr[\hat b=b^\star\mid b^\star\in\mathcal{F}]
\ge \rho\,\mathrm{cap}(P).
\label{eq:dominance}
\end{equation}
\end{proposition}

\emph{Proof sketch.} Passing from $S$ to $P$ intersects the success event with
additional pairwise comparisons, so $\mathrm{cap}(S)\ge\mathrm{cap}(P)$.
Conditioning on $b^\star\in\mathcal{F}$ and using the stated noise independence
then gives Eq.~\eqref{eq:dominance}.

The sub-Gaussian maximal inequality gives the noise scale
\[
\mathbb{E}\!\left[\max_{i\le n}\varepsilon_i\right]
\le \sigma\sqrt{2\ln n}
\]
(Thm.~2.5 of~\cite{boucheron2013concentration}). For Gaussian errors, where
this logarithmic growth is tight, balancing it against a best-item margin
$\Delta$ suggests the characteristic capacity
\begin{equation}
n^\star\approx \exp(\Delta^2/2\sigma^2).
\label{eq:capacity}
\end{equation}

For $\rho>0$, filtering improves end-to-end selection exactly when
$\Pr[\hat b=b^\star\mid b^\star\in\mathcal{F}]>
\mathrm{cap}(P)/\rho$.

The archive-scale structure summarized in
Table~\ref{tab:origination_evidence} supplies a pre-cascade originator signal
for this filter; \S\ref{sec:trait} converts it into routing features.

\section{Methodology}\label{sec:method}

\begin{figure*}[t]
  \centering
  \includegraphics[width=\textwidth,pagebox=cropbox]{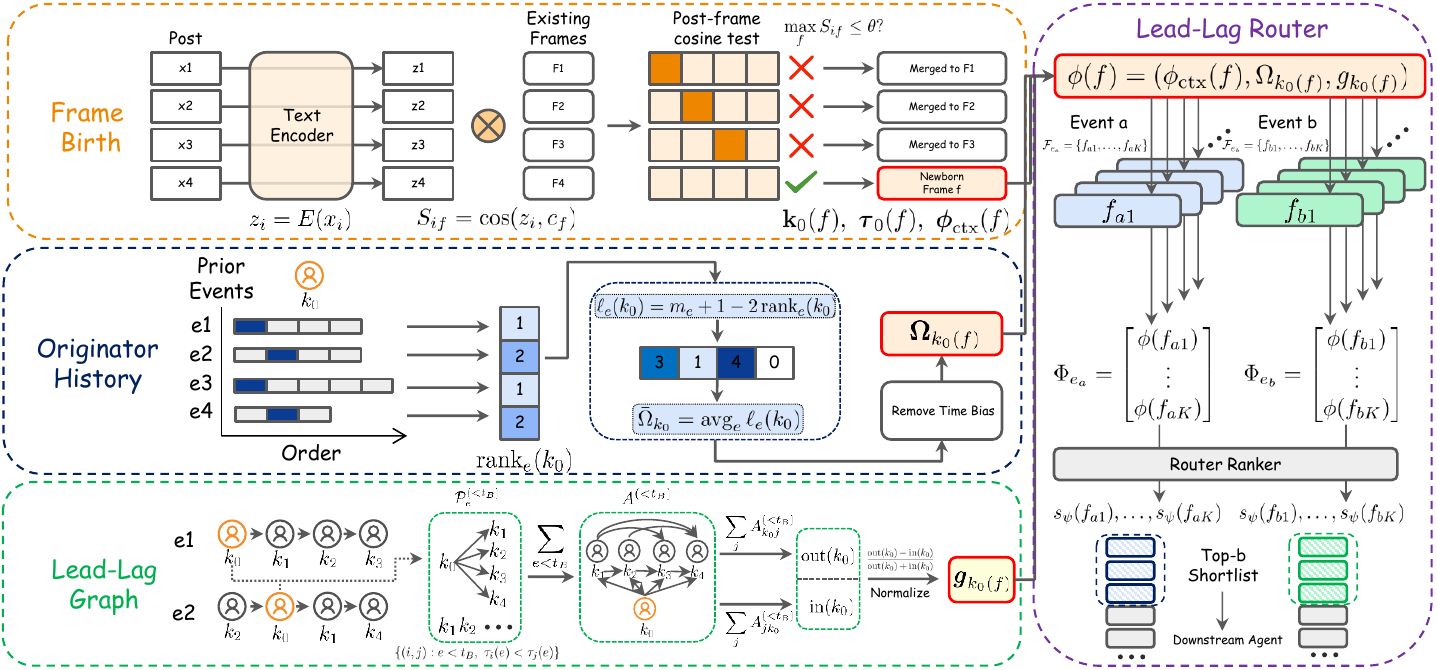}
  \caption{Lead-Lag Router mechanism: a streaming novelty test forms newborn
  frames, whose origin-time context and historical originator signals
  ($\Omega$, $g$) feed a listwise ranker that emits an event-wise shortlist
  for downstream reasoning.}
  \Description{Pipeline showing newborn-frame construction, historical
  originator features, and the lead-lag graph feeding a listwise router that
  emits a top-b shortlist for a downstream financial agent.}
  \label{fig:llr_method_pipeline}
\end{figure*}

LLR turns the role separation established in Table~\ref{tab:origination_evidence}
into the point-in-time gate of \S\ref{sec:task}. Each newborn frame combines origin-time context with
$\Omega$, its originator's persistent early-entry role, and $g$, its relational
precedence among co-attending accounts. A zero-text listwise model ranks the
frames. Figure~\ref{fig:llr_method_pipeline} and Algorithm~\ref{alg:llr} show
the pipeline; every feature for block $B$ uses only posts before its cutoff
$t_B$.

\begin{algorithm}[t]
\SetAlgoLined
\DontPrintSemicolon
\KwIn{Stream $\mathcal{P}$; temporal blocks $\{B\}$; thresholds $\kappa,\theta$; cap $K$}
\KwOut{Trained zero-text ranker $s_\psi$}
\BlankLine
\ForEach{block $B$ with cutoff $t_B$}{
  $\mathcal{H}_B\leftarrow\{p\in\mathcal{P}:\tau(p)<t_B\}$\;
  $A_B\leftarrow\bigl[A_{ij}^{(<t_B)}\bigr]$ by Eq.~\eqref{eq:leadlagadj}\;
  $\Omega_k^{(B)},g_k^{(B)}\leftarrow\mathrm{LeadLagFeatures}(\mathcal{H}_B,A_B,k)$, with missing accounts set to $0$\;
  \ForEach{$e\in B$ such that $|\mathcal{K}_e|\ge\kappa$}{
    $\mathcal{F}_e\leftarrow\mathrm{Novelty}_{\theta}(e)$,\quad
    $\mathcal{C}_e\leftarrow\mathrm{first}_{K}(\mathcal{F}_e)$\;
    \ForEach{$f\in\mathcal{C}_e$}{
      $\phi_f\leftarrow(\phi_{\mathrm{ctx}}(f),\Omega_{k_0(f)}^{(B)},g_{k_0(f)}^{(B)})$,\quad
      $y_f\leftarrow\log(1+R(f))$\;
    }
  }
}
$s_\psi\leftarrow\arg\min_{\psi}\sum_e
\mathcal{L}_{\mathrm{XENDCG}}\bigl(\{s_\psi(\phi_f),y_f:f\in\mathcal{C}_e\}\bigr)$\;
\Return{$s_\psi$}\;
\caption{Lead-Lag Router}
\label{alg:llr}
\end{algorithm}

\subsection{Frame construction}\label{sec:frames}
For each symbol-day event (\S\ref{sec:task}), we keep each KOL's earliest
post. Frames are built by
a streaming novelty pass~\cite{petrovic2010streaming}: MiniLM
embeddings~\cite{wang2020minilm} are merged into the nearest existing frame if
cosine similarity exceeds $\theta{=}0.50$, otherwise they open a new frame. We
keep the first $K{=}10$ frames per event, labeled by same-day reach
(Eq.~\eqref{eq:reach}). MiniLM at $\theta{=}0.50$ is the anchor labeler; the main
experiment also uses Qwen3-Emb-4B and BGE-base thresholds chosen to match frame
granularity.

\subsection{Lead-lag graph features}\label{sec:trait}
The account-level role $\Omega_k$ summarizes persistent early entry. Within an
event $e$, we order participating accounts by first-post time and assign account
$k$ the net lead
$\ell_e(k)=m_e+1-2\,\mathrm{rank}_e(k)$, where $m_e$ is the number of
participants. We average $\ell_e(k)$ over the account's prior events
$\mathcal{E}_k^{(<t)}$ (at least four):
\[
\bar\Omega_k=|\mathcal{E}_k^{(<t)}|^{-1}
\sum_{e\in\mathcal{E}_k^{(<t)}}\ell_e(k).
\]
Because $\bar\Omega_k$ correlates with median UTC posting hour
($\rho=-.77$), $\Omega_k$ residualizes it against a quadratic in that hour. It
therefore measures historical temporal precedence, not textual novelty,
forecasting skill, or private information.

For cutoff $t$, define the historical directed adjacency
\begin{equation}
A_{ij}^{(<t)}
=\sum_{e:\,e<t}\mathbf{1}\{i,j\in e\}\mathbf{1}\{\tau_i(e)<\tau_j(e)\},
\label{eq:leadlagadj}
\end{equation}
where $\tau_i(e)$ is account $i$'s first post time in event $e$. Let
$\mathrm{out}(k)=\sum_j A_{kj}^{(<t)}$ and $\mathrm{in}(k)=\sum_j A_{jk}^{(<t)}$.
Their difference $\delta(k)=\mathrm{out}(k)-\mathrm{in}(k)$ is positive when $k$
historically leads its co-attending accounts and negative when it follows.

The two signals read historical origination at different scales (the middle
and bottom lanes of Figure~\ref{fig:llr_method_pipeline}). $\Omega_k$ summarizes
an account's persistent early-entry role across events, whereas $g_k$ measures
its net precedence relative to
co-attending accounts:
\begin{equation}
g_k=
\begin{cases}
\dfrac{\delta(k)}{\mathrm{out}(k)+\mathrm{in}(k)},&
\mathrm{out}(k)+\mathrm{in}(k)>0,\\[0.6em]
0,&\mathrm{out}(k)+\mathrm{in}(k)=0.
\end{cases}
\label{eq:gnetrate}
\end{equation}
Accounts with no prior lead-lag edges also receive $\Omega_k{=}0$. The
normalization prevents posting volume from masquerading as origination: $g$ is
nearly volume-orthogonal ($\rho{=}0.010$ with total activity), whereas raw
divergence is activity-confounded ($\rho{=}{-}0.21$).

\begin{proposition}[Net-lead rate as a one-step HodgeRank potential]
\label{prop:onestep}
Let $L=D-W$ be the weighted comparison Laplacian with
$w_{ij}=A_{ij}^{(<t)}+A_{ji}^{(<t)}$ and
$D_{kk}=\mathrm{out}(k)+\mathrm{in}(k)$. With normalized pairwise preferences,
the HodgeRank normal equations reduce to $Ls=\delta$, whose solution is
$s^\star=L^{+}\delta$. Starting Jacobi iteration from $s^{(0)}=0$ gives, for
non-isolated nodes,
\begin{equation}
g=D^{-1}\delta=s^{(1)},
\label{eq:onestep}
\end{equation}
with $g_k=0$ assigned to isolated nodes.
\end{proposition}

Here the weighted divergence at node $k$ is exactly
$\mathrm{out}(k)-\mathrm{in}(k)=\delta(k)$, so $g_k$ is a diagonally
preconditioned one-step approximation to the global precedence potential.
Empirically $g$ and $L^{+}\delta$ correlate $0.98$, and the full solve does not
improve ranking. PageRank and HITS remain graph baselines because they measure
recursive connectivity rather than divergence.

\subsection{Router training and deployment}\label{sec:ranker}
Each candidate frame is represented by
\[
\phi(f)=\bigl(\phi_{\mathrm{ctx}}(f),
\Omega_{k_0(f)},g_{k_0(f)}\bigr),
\]
where $\phi_{\mathrm{ctx}}$ contains origin-time activity, audience, and timing
controls; $\Omega_k$ and $g_k$ add the originator's persistent and relational
roles. No post text is used after frame construction.

We train $s_\psi$ as a LightGBM ranker~\cite{ke2017lightgbm} with the listwise
XENDCG objective~\cite{bruch2021xendcg}. Each event is a query group; relevance
grades are $32$-quantile bins of realized log-reach.
Hyperparameters are selected by an inner temporal split within the training
window. At scoring time, LLR evaluates a shallow tree ensemble over precomputed
scalars, at microsecond latency and zero token cost.

\phantomsection\label{sec:gate}
The same score supports two downstream uses: a budgeted gate that forwards only
a shortlist to an expensive reasoner, and a standalone detector of large-reach
events. Both are evaluated as application studies.

\section{Experiments}\label{sec:experiments}

We evaluate LLR on the point-in-time ranking task in \S\ref{sec:task} and use
the same score for LLM triage and early event detection. All results come from
archived files released with our code; internal variants appear only in the
ablation study.

\subsection{Experimental Setup}
\label{sec:exp_setup}
The downstream benchmark is a dense $17$-symbol subset of the archive,
containing $4.6{\times}10^5$ posts from $641$ financial KOL accounts over
large-cap equities, index ETFs, and major cryptocurrencies. Following
\S\ref{sec:task}, we retain events with at least $\kappa{=}8$ KOLs and rank
their first $K{=}10$ frames by same-day log follower-weighted reach.

We compare three calibrated frame
constructors: MiniLM@$0.50$, Qwen3-Emb-4B@$0.55$, and BGE-base@$0.78$. Their
thresholds calibrate encoder-specific cosine scales to about five frames per
event; they are not ranking hyperparameters. MiniLM is the lightweight anchor
for subsequent studies; early streaming first-story detection reported similar
threshold robustness~\cite{petrovic2010streaming}.

We report NDCG@3 and Hit@1 for top-of-list accuracy, Mass@3 for captured
follower-weighted reach, and JS divergence between predicted and realized
attention distributions; smaller JS indicates closer distributional agreement.
Applications and ablations use five rolling one-year windows
from 2021-06 to 2026-06, with symbol-balanced bootstrap intervals where noted.

\paragraph{Protocol.}
All features and hyperparameters use pre-test data only. For the main table, we
fit before 2025-01, validate on 2025-01--2025-06, refit on
2024-06--2025-06, and test on 2025-06--2026-06; all ranges are left-closed and
right-open. The test set has $2{,}304$ symbol-day events and $12{,}489$ frames.
Frame thresholds are calibrated only on training data, and block-level account
and graph features use posts before the cutoff (\S\ref{sec:trait}). All
trainable baselines use the same temporal splits. OL-Origin is a zero-text
pointwise ridge regressor of $\log(1+R(f))$ on LLR's feature vector
$\phi(f)=(\phi_{\mathrm{ctx}}(f),\Omega_{k_0(f)},g_{k_0(f)})$; other trainable
baselines share LLR's listwise ranker, while LLMs score candidates directly.
Detailed configurations are released with our code.

\subsection{Main Results}
\label{sec:main_results}
Table~\ref{tab:main_results} compares LLR with direct LLM scoring, text
encoders, and prior social-media baselines under all three frame constructors.
Internal LLR variants are deferred to \S\ref{sec:ablation}.

\begin{figure}[!t]
\centering
\includegraphics[width=.95\columnwidth]{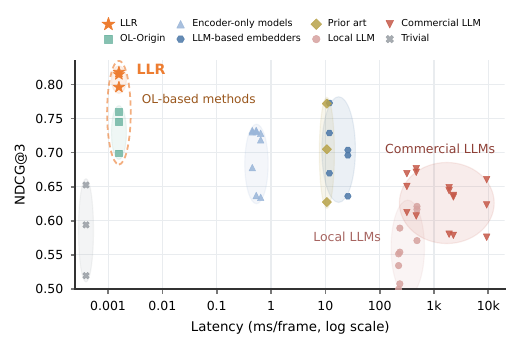}
\caption{Quality--latency frontier over the three frame constructors.}
\Description{Scatter plot of NDCG at three against logarithmic scoring latency;
LLR occupies the high-quality, low-latency region, while text encoders and LLMs
require progressively more latency.}
\label{fig:scoring_cost}
\end{figure}

\begin{figure}[!t]
\centering
\includegraphics[width=.95\columnwidth]{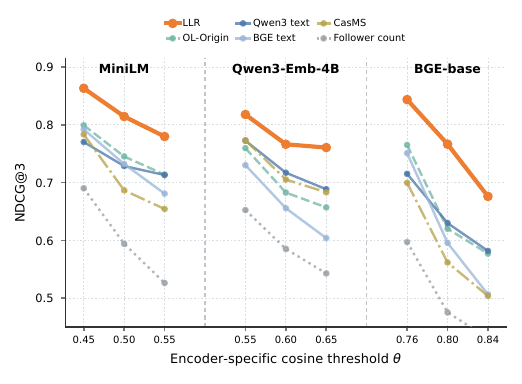}
\caption{Sensitivity to encoder-specific frame-construction thresholds.}
\Description{Three line charts for MiniLM, Qwen, and BGE frame constructors
showing NDCG at three across encoder-specific thresholds; LLR remains above the
comparison methods throughout.}
\label{fig:threshold_sensitivity}
\end{figure}

\begin{table*}[!t]
\centering
\tiny
\setlength{\tabcolsep}{2.15pt}
\caption{Point-in-time ranking on the 2025-06--2026-06 test window.
N=\mbox{NDCG@3}, H=\mbox{Hit@1}, M=\mbox{Mass@3}; lower JS is better.
Bold marks LLR; underlining marks the best baseline without origin structure.
Gains use rounded values and report relative reduction for JS.}
\label{tab:main_results}
\resizebox{.94\textwidth}{!}{%
\begin{tabular}{llrrrrrrrrrrrr}
\toprule
\multirow{2}{*}{Family} & \multirow{2}{*}{Method}
& \multicolumn{4}{c}{MiniLM@0.50}
& \multicolumn{4}{c}{Qwen3@0.55}
& \multicolumn{4}{c}{BGE@0.78} \\
\cmidrule(lr){3-6}\cmidrule(lr){7-10}\cmidrule(lr){11-14}
& & N$\uparrow$ & H$\uparrow$ & M$\uparrow$ & JS$\downarrow$
& N$\uparrow$ & H$\uparrow$ & M$\uparrow$ & JS$\downarrow$
& N$\uparrow$ & H$\uparrow$ & M$\uparrow$ & JS$\downarrow$ \\
\midrule
\multirow{2}{*}{Trivial}
& random
& .545 & .230 & .679 & .319
& .560 & .261 & .698 & .313
& .481 & .207 & .610 & .355 \\
& follower count
& .594 & .310 & .713 & .330
& .652 & .345 & .782 & .303
& .520 & .268 & .653 & .377 \\
\midrule
\multirow{3}{*}{Local LLM}
& Llama3.1-8B
& .534 & .238 & .665 & .490
& .551 & .253 & .690 & .493
& .500 & .239 & .629 & .507 \\
& Qwen2.5-7B
& .554 & .257 & .684 & .483
& .589 & .285 & .732 & .470
& .508 & .237 & .640 & .502 \\
& Gemma3-12B
& .621 & .322 & .737 & .434
& .617 & .318 & .745 & .437
& .571 & .288 & .703 & .459 \\
\midrule
\multirow{6}{*}{Commercial LLM}
& Claude Sonnet 5
& .667 & .400 & .779 & .394
& .664 & .372 & .786 & .399
& .581 & .318 & .711 & .447 \\
& DeepSeek V4 Flash
& .623 & .366 & .727 & .417
& .660 & .386 & .775 & .397
& .576 & .302 & .708 & .460 \\
& Xiaomi MiMo-v2.5
& .637 & .367 & .742 & .407
& .635 & .351 & .756 & .419
& .579 & .325 & .691 & .435 \\
& Minimax-M3
& .648 & .381 & .757 & .408
& .644 & .364 & .765 & .409
& .580 & .322 & .697 & .440 \\
& Gemini 3.1 Flash Lite
& .669 & .390 & .769 & .387
& .650 & .369 & .772 & .410
& .612 & .344 & .732 & .424 \\
& GPT-5.4
& .671 & .409 & .775 & .384
& .676 & .399 & .787 & .383
& .607 & .361 & .717 & .414 \\
\midrule
\multirow{5}{*}{Prior art}
& node2vec~\cite{grover2016node2vec}
& .492 & .185 & .625 & .331
& .555 & .233 & .704 & .310
& .513 & .222 & .656 & .352 \\
& IP algorithm~\cite{romero2011influence}
& .557 & .239 & .676 & .317
& .548 & .249 & .693 & .310
& .535 & .293 & .642 & .352 \\
& Stable spreader~\cite{yamada2025identifying}
& .680 & .387 & .788 & .303
& .685 & .400 & .807 & .295
& .599 & .316 & .722 & .335 \\
& Expert track record~\cite{zhou2025unleashing}
& .682 & .393 & .779 & .305
& .690 & .406 & .807 & .299
& .611 & .325 & .734 & .340 \\
& CasMS~\cite{zhou2024modeling}
& .705 & .444 & .800 & \underline{.272}
& .772 & .539 & \underline{.855} & \underline{.245}
& .627 & .352 & .745 & .324 \\
\midrule
\multirow{5}{*}{Text encoder}
& E5-Mistral-7B
& .696 & .424 & .788 & .313
& .704 & .451 & .803 & .313
& .636 & .379 & .739 & .354 \\
& FinBERT~\cite{araci2019finbert}
& .731 & \underline{.450} & .820 & .276
& .732 & .473 & .832 & .287
& .637 & .376 & .742 & .336 \\
& Qwen3-Embedding-4B
& .729 & .444 & .819 & .285
& \underline{.773} & \underline{.546} & .853 & .251
& .670 & .408 & \underline{.778} & .316 \\
& BERT-base
& .728 & .438 & \underline{.825} & .277
& .719 & .461 & .823 & .297
& .634 & .353 & .752 & .346 \\
& BGE-base
& \underline{.732} & .449 & .819 & .274
& .730 & .483 & .825 & .278
& \underline{.678} & \underline{.412} & .770 & \underline{.309} \\
\midrule
\multirow{1}{*}{Zero-text} & OL-Origin ridge
& .745 & .436 & .836 & .274
& .760 & .489 & .860 & .268
& .699 & .417 & .819 & .309 \\
\midrule
\rowcolor{GainRow}
& \emph{Gain vs underlined}
& \gain{+11\%} & \gain{+26\%} & \gain{+7\%} & \gain{+21\%}
& \gain{+6\%} & \gain{+10\%} & \gain{+4\%} & \gain{+17\%}
& \gain{+17\%} & \gain{+31\%} & \gain{+14\%} & \gain{+20\%} \\
\rowcolor{LLRRow}
Ours & \textbf{LLR}
& \textbf{.815} & \textbf{.565} & \textbf{.885} & \textbf{.214}
& \textbf{.818} & \textbf{.602} & \textbf{.886} & \textbf{.203}
& \textbf{.796} & \textbf{.541} & \textbf{.885} & \textbf{.246} \\
\bottomrule
\end{tabular}}
\end{table*}

LLR leads all twelve cells, with every gain-row difference significant under a
paired symbol-balanced bootstrap ($B{=}4000$, $90\%$ level). Its lead over
text-reading and cascade baselines indicates that historical origination roles
are informative before financial attention becomes visible.
Figure~\ref{fig:scoring_cost} adds online latency: LLR scores precomputed
features in $.0016$ ms per frame, roughly four orders faster than large
encoders and five to six orders faster than the tested LLMs, while retaining
the highest NDCG@3. Latency uses batch per-query means for text encoders and
CasMS ($n{=}128$), completed serial runs for local LLMs, batch cache records
for commercial models, and the measured origin-feature path for LLR.

\begin{figure}[htbp]
\centering
\includegraphics[width=.78\columnwidth]{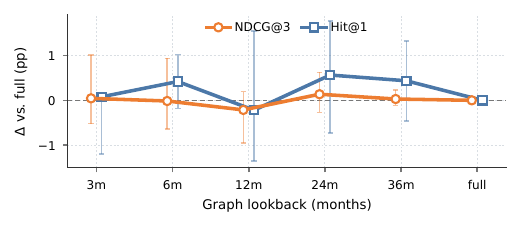}
\caption{Lookback stability of the normalized net-lead rate $g_k$,
relative to full-history performance.}
\Description{Line chart showing small changes in ranking metrics as lead-lag
history varies from three months to the full available history.}
\label{fig:lookback_stability}
\end{figure}

\paragraph{Stability checks.}
\label{sec:threshold_sensitivity}
LLR remains first across all nine encoder-specific threshold settings;
increasing $\theta$ creates finer, harder candidate sets and lowers all methods
(Figure~\ref{fig:threshold_sensitivity}). The ordering also holds over
$\kappa\in\{6,8,10\}$ and $K\in\{5,10,15\}$ ($20/20$ paired CIs exclude zero).
Across three-month to full-history lookbacks, pooled NDCG@3 and Hit@1 vary by
less than $.01$ (Figure~\ref{fig:lookback_stability}), so recent activity
suffices. All $18$ asset-class gains are positive; $90\%$ CIs exclude zero in
$6/6$ equity, $5/6$ ETF, and $2/6$ crypto comparisons, consistent with more
stable equity origination roles. Only
$0.04\%$ of originators fall below the history gate and default to
$\Omega{=}g{=}0$.

\subsection{Application Studies}
\label{sec:applications}
We next test two financial-monitoring decisions: allocating limited reasoning
across simultaneous narratives and flagging those likely to dominate subsequent
attention.

\paragraph{LLM triage: routing before reasoning.}
For this application, we use each eligible symbol-day's first $30$ frames,
lifting the main study's $K{=}10$ cap. Across $200$ days in five rolling
windows, six LLMs select three narratives from the raw pool or an LLR top-$10$
shortlist (Figure~\ref{fig:llr_agent_workflow}); the DeepSeek sweep also tests
arrival-order and random shortlists. Capture is selected follower-weighted
reach divided by the event's oracle top-three reach.

\begin{figure}[htbp]
\centering
\includegraphics[width=.92\columnwidth]{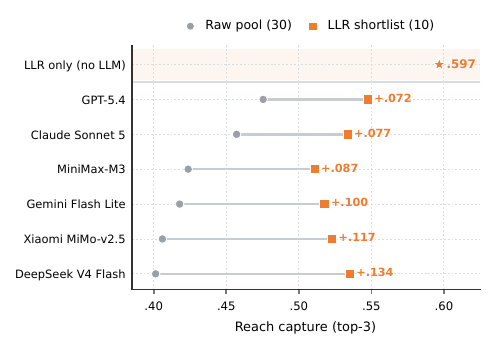}
\caption{Paired triage shifts across commercial LLMs (top-3 reach capture).}
\Description{Paired markers show that an LLR shortlist improves top-three reach
capture for each of six commercial LLMs relative to the raw candidate pool.}
\label{fig:triage_backbone}
\end{figure}

\begin{figure}[htbp]
\centering
\includegraphics[width=.92\columnwidth]{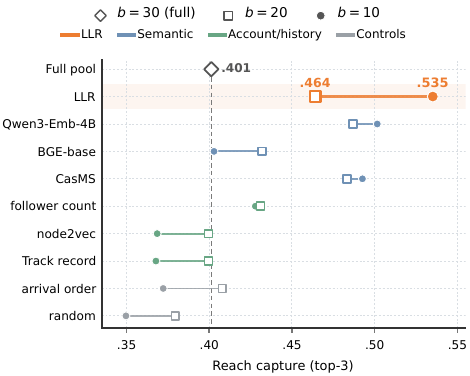}
\caption{Dilution dose-response under DeepSeek V4 Flash.}
\Description{Reach capture declines as the candidate budget grows from an LLR
shortlist toward the full pool; semantic, account-history, and control
shortlists are shown for comparison.}
\label{fig:triage_dose}
\end{figure}

LLR shortlisting improves all six models by $+.072$ to $+.134$
(Table~\ref{tab:triage}; Figure~\ref{fig:triage_backbone}); the DeepSeek gain
is significant at the day level ($90\%$ CI $[+.101,+.168]$). The budget sweep in
Figure~\ref{fig:triage_dose} matches Proposition~\ref{prop:dilution}: capture
falls as the shortlist grows toward the full pool
($.535 \to .464 \to .401$); arrival-order ($.372$) and random ($.350$)
shortlists do not recover it. At $b{=}10$, LLR also beats the best semantic
($.502$) and account/history ($.428$) shortlisters; at $b{=}20$, it converges
with the strongest semantic alternatives. Without an LLM, LLR's own top three
capture $.597$, as the downstream LLM is not optimized to preserve LLR's reach-based ordering.

\begin{table}[htbp]
\centering
\scriptsize
\caption{LLM triage over five rolling windows ($200$ decision days).
$^\dagger$: day-level paired $90\%$ bootstrap CI $[+.101,+.168]$.}
\label{tab:triage}
\begin{tabularx}{.92\columnwidth}{@{}Yccc@{}}
\toprule
Downstream LLM & Raw burst (30) & +LLR shortlist (10) & $\Delta$ \\
\midrule
GPT-5.4               & .475 & .548 & +.072 \\
Claude Sonnet 5       & .457 & .534 & +.077 \\
Minimax-M3            & .424 & .511 & +.087 \\
Gemini 3.1 Flash Lite & .418 & .518 & +.100 \\
Xiaomi MiMo-v2.5      & .406 & .523 & +.117 \\
DeepSeek V4 Flash     & .401 & .535 & +.134$^\dagger$ \\
\midrule
\rowcolor{LLRRow}
\textbf{LLR-only top-3 (no LLM)} & --- & \textbf{.597} & --- \\
\bottomrule
\end{tabularx}
\end{table}

\paragraph{Early attention-breakout detection.}
At the first post, the standalone detector predicts whether a newborn narrative
will enter the symbol's top reach decile, before follow-on posts, reshares, or
adopters. Table~\ref{tab:event} reports PR-AUC and ROC-AUC over $80$ eligible
symbol-window cells from the same five rolling windows.

LLR reaches $.333$ PR-AUC and $.790$ ROC-AUC. Its PR-AUC lead is significant
over Qwen3-Embedding-4B and CasMS ($90\%$ CIs: $+.065$ $[+.040,+.093]$ and
$+.081$ $[+.056,+.107]$); R-precision preserves the ordering
($.344$ vs.\ $.282$). Text-only LLM detectors peak at $.207$ PR-AUC: content
at birth reveals less than LLR's point-in-time structural signal.

\begin{table}[htbp]
\centering
\footnotesize
\caption{Early attention-breakout detection over five rolling windows ($80$
eligible symbol-window cells).}
\label{tab:event}
\begin{tabularx}{.92\columnwidth}{@{}Ycc@{}}
\toprule
Method & PR-AUC $\uparrow$ & ROC-AUC $\uparrow$ \\
\midrule
Expert track record~\cite{zhou2025unleashing} & .103 & .500 \\
random & .118 & .495 \\
node2vec~\cite{grover2016node2vec} & .123 & .482 \\
follower count & .153 & .589 \\
BGE-base & .168 & .576 \\
CasMS~\cite{zhou2024modeling} & .254 & .711 \\
Qwen3-Embedding-4B & .269 & .714 \\
\midrule
\rowcolor{BlockRow}\multicolumn{3}{@{}l}{\emph{Local LLM}} \\
Local LLM detectors (range) & .122--.154 & .513--.596 \\
\rowcolor{BlockRow}\multicolumn{3}{@{}l}{\emph{Commercial LLM}} \\
Xiaomi MiMo-v2.5 & .153 & .593 \\
DeepSeek V4 Flash & .168 & .605 \\
Minimax-M3 & .182 & .618 \\
Claude Sonnet 5 & .189 & .644 \\
Gemini 3.1 Flash Lite & .201 & .647 \\
GPT-5.4 & .207 & .665 \\
\midrule
\rowcolor{LLRRow}
\textbf{LLR} & \textbf{.333} & \textbf{.790} \\
\bottomrule
\end{tabularx}
\end{table}

\subsection{Ablation and Mechanism}
\label{sec:ablation}
Table~\ref{tab:ablation} tests the structure terms, the account--topology
assignment, and divergence against centrality.

\begin{table}[htbp]
\centering
\footnotesize
\caption{Ablations over five rolling windows (MiniLM@$0.50$).
N=\mbox{NDCG@3}, H=\mbox{Hit@1}; deltas use each block's baseline.
$^\dagger$: symbol-balanced $90\%$ CI excludes zero.}
\label{tab:ablation}
\begin{tabularx}{.92\columnwidth}{@{}Yrrrr@{}}
\toprule
Variant & N$\uparrow$ & H$\uparrow$ & $\Delta$N & $\Delta$H \\
\midrule
\rowcolor{BlockRow}\multicolumn{5}{@{}l}{\emph{Structure add-ons, vs. PIT controls}} \\
PIT controls & .781 & .514 & -- & -- \\
+ account role $\Omega_k$ & .783 & .517 & +.002 & +.003 \\
+ graph rate $g_k$ & .785 & .530 & +.003 & +.016$^\dagger$ \\
\rowcolor{LLRRow}
\textbf{LLR: $\Omega_k+g_k$} & \textbf{.787} & \textbf{.531} & \textbf{+.005} & \textbf{+.017} \\
\midrule
\rowcolor{BlockRow}\multicolumn{5}{@{}l}{\emph{Identity validity, vs. real LLR}} \\
Shuffled topology & .769 & .502 & -.017$^\dagger$ & -.029$^\dagger$ \\
\midrule
\rowcolor{BlockRow}\multicolumn{5}{@{}l}{\emph{Graph operator, vs. PIT+$\Omega_k$}} \\
PageRank & .784 & .519 & +.003 & +.001 \\
HITS hub & .783 & .519 & +.002 & +.002 \\
Influence-passivity & .781 & .516 & -.001 & -.002 \\
\rowcolor{LLRRow}
\textbf{net-lead rate $g_k$} & \textbf{.786} & \textbf{.534} & \textbf{+.005} & \textbf{+.016}$^\dagger$ \\
\bottomrule
\end{tabularx}
\end{table}

Both structure terms improve point-in-time controls, with $g_k$ supplying most
of the Hit@1 gain ($+.016$, the only individually significant increment).
Shuffling the account--topology assignment trails real LLR by $.017$ NDCG and
$.029$ Hit and falls below its matched no-graph control ($-.007$ NDCG, $90\%$ CI
$[-.012,-.002]$), tying the gain to identity-specific structure. On the same
graph, PageRank, HITS, and influence--passivity add nothing, whereas $g_k$
does. Its row is an independent run, explaining the slight difference from the
LLR row above. Centrality captures prominence in financial attention, whereas
$g_k$ captures repeated precedence in introducing asset narratives.

\section{Discussion and Future Work}

\paragraph{Case in point.}
The origination role is distinct from audience size: in $28.8\%$ of the test
events where LLR's top pick is the realized top-reach frame, the winning
originator has fewer
followers than the event's median candidate. One ETH event in July 2025
isolates this---an account in the $23$rd follower percentile originated the
frame and ranked first by $\Omega$, and LLR placed it first at birth while the
follower-count baseline and both text encoders placed it fourth; it then drew
$18$ adopters and $96\%$ of the event's reach. Content and popularity missed it
at the moment that mattered; originator-aware structural features identified it.

\paragraph{Boundaries.}
The benchmark uses a curated KOL pool,
which excludes cold starts by construction; three months is the shortest
history validated here, and true cold starts remain open. The lead is strongest
in equities and remains positive but less consistently significant in ETFs and
crypto. LLR predicts diffusion, not returns: it decides which narratives
deserve reasoning and
does not replace the trading judgment downstream. The role is a property of
current posting behavior; if origination-based routing became widespread, the
window it exploits could compress.

\paragraph{Future work.}
Plugging the router into a full agent loop would test whether earlier,
cleaner narrative intake improves portfolio-level outcomes rather than
selection capture alone. Rebuilding the lead-lag graph on other platforms and
languages would test whether stable origination roles are a general property
of financial attention networks. A central economic question is whether
persistent originators produce information or broker attention.

\section{Conclusion}

Financial agents must decide, at the instant a narrative appears, whether it
deserves reasoning---before any cascade, reshare, or popularity exists. We
showed that financial KOL streams contain a stable lead-lag origination
structure: some accounts repeatedly introduce asset narratives before others,
nearly independently of audience size, consistent with distinct origination
and amplification roles. Encoding this structure as degree-normalized
divergence yields the Lead-Lag Router, a zero-text ranker that outperforms all
evaluated baselines at microsecond cost. Ablations tie the gain to real
account--topology alignment and temporal precedence rather than centrality.
Across narrative ranking, LLM triage, and early attention-breakout detection,
LLR provides a low-cost intake layer for financial agents.

\begin{acks}
This work was supported by MOE Tier-1 Fund A-8003266.
\end{acks}

\bibliographystyle{ACM-Reference-Format}
\bibliography{refs}
\end{document}